\documentclass[pre, twocolumn, aps, 10pt]{revtex4-2}

\usepackage{amsmath,amssymb}
\usepackage{graphics,graphicx}
\usepackage{psfrag}
\usepackage{color}
\newcommand{\udg}{\affiliation{Departamento de Física, CUCEI, Universidad de Guadalajara, Guadalajara, Jalisco, México}}

\begin{document}

 \title{Dynamical scaling for the spatial distribution of persistent sites for conserved dynamics in one dimension}

 \author{Soham Biswas}
  \email{soham.biswas@academicos.udg.mx}
  \udg
 \author{Dalia Hernandez  }
 \udg

\begin{abstract}
The behaviour of persistent sites under spin-exchange dynamics remains less explored. Earlier works involving spin flip dynamics assumed that the spins and the persistent sites shared a single correlation length in their two-point correlation function. That assumption has been overturned recently, when domain-size-dependent global spin-exchange dynamics revealed two distinct length scales. To deepen understanding of the dynamics, in this paper we study scaling properties for the spatial distribution of persistent sites for the domain-size-dependent dynamics using a combination of numerical simulations and scaling arguments. We have also studied the persistence probability for the global spin exchange dynamics with nearest-neighbor interactions (namely, a version of the Schelling model) for the first time and show that conserved dynamics alone do not guarantee the existence of two different length scales in the system.

\end{abstract}
\maketitle
\setcounter{figure}{0}
\renewcommand{\thefigure}{\arabic{figure}}

\section{Introduction}
Over the past few decades, several dynamical models have been studied that exhibits dynamical critical behaviour, \cite{Fol,Fortu,Stau,Muse} to model the temporal evolution of diverse socio-economic systems. Among these, two important frameworks are non-conserved spin-flip dynamics and conserved spin-exchange dynamics following a zero-temperature quench.
Evolution of opinions of an agent under the influence of his/her surroundings has been studied using spin flip dynamics \cite{Fortu,Weid}. On the other hand spin exchange has been used for modelling the segregation dynamics, as the agents look for a better living environment of their choice \cite{Stau,Sche}.

In this paper, we study the spin exchange dynamics for one-dimensional Ising spin systems that model residential segregation. Starting from a disordered configuration, pairs of spins/persons exchange positions/houses, leading to the growth of spin domains or segregated regions in the lattice over time \cite{Sche,Mey}. The decrease of energy of the system can be seen as the increase of happiness of the society. Spin exchange can happen not only within nearest neighbours, but also at arbitrary distances making it a Global spin exchange dynamics.

We study two types of spin interactions. In the first one, we consider the recently introduced global spin-exchange model, in which each spin interacts with its nearest domains \cite{Un}, mimicking the influence of social pressure on individual decisions of exchanging their positions.  Reported results has identified this model as the first example in which the correlation length for the two point correlation of the persistent sites (a non-Markovian measure \cite{BrayMajumdar, MajumdarSire}) and the length scale for the growth of ordered regions of the spin lattice (a Markovian measure) scales differently with time. For the second model of Global spin exchange, each spin interacts with its nearest neighbors. This model is known as Schelling model that is a well-established for studying the social segregation in real-world \cite{SchA0,SchA1,SchA3}.   In the phenomenon of social segregation, persistence talks about the individuals who do not need to move from their positions for the formation of a happy society around them.

For the domain size dependent Global spin exchange dynamics we study the details of the dynamical scaling behaviour that have not been addressed earlier. For Schelling model we study persistence for the first time and show that this model does not have two length scales confirming that Global spin exchange dynamics is not the sole ingredient to guarantee the existence of two different length scale in the system.

\section{ Ising spin flip dynamics}
The non-equilibrium spin flip dynamics of the Ising model produced by a sudden drop of temperature from infinite to zero has been extensively studied. The system is driven from a complete random initial configuration towards it's minimum energy state by spin flips.
Hamiltonian for one dimensional Ising model with nearest neighbour interaction without external magnetic field will be $H=- \sum_{i\neq j}J_{ij} s_i s_j$, where  $s=\{\pm 1\}$ is the state of a spin and $J_{ij}$ is the strength of interaction between the spin at site $i$ and the spin at site $j$. At zero temperature, following Glauber algorithm, a spin flip is accepted if the associated energy change satisfies $\Delta H<0$, rejected if $\Delta H>0$, and accepted with probability $1/2$ if $\Delta H=0$. For a system of $N$ spins, a unit of time $t$ corresponds to $N$ successive attempts to update a randomly selected spin. In this section we revisit the scaling behaviour for domain growth and persistence probability for one-dimensional Ising spin system with periodic boundary conditions to establish the framework for further discussions.

 In general, when a system evolves critically, the ordering process can be characterized by a length scale that grows as $t^{1/z}$,  where $z$ is the domain growth exponent or ordering exponent. Examples of such length scale include the correlation length for the two point correlator of two spins or the average domain sizes $d_s$. For zero tempoerature Glauber dynamics of 1-d Ising spin system, fraction of domain walls $d_w = 1/d_s \sim t^{-1/z}$ with  $z=2$ \cite{KrapivskyBook}.

Persistence probability $P(t)$, that is, the probability that a site remains unaffected by the event of spin flip until time $t$ has been studied for the Ising spin flip dynamics. In this non-Marcovian measure once a spin flips it is not persistent for the rest of the dynamics. $P(t)\sim t^{-\theta}$ where $\theta$ is the persistent exponent. For the one dimensional Ising spin flip dynamics $\theta=0.375$.

  Two point correlation for the persistent sites  $C(r,t)$ can be defined as the probability that site $i + r$ is persistent if site $i$ is also persistent

  \begin{equation} \label{cr}
   C(r,t)\equiv \frac{<\rho_{i,t}\rho_{i+r,t}>_i}{< \rho_{i,t}>_i}
  \end{equation}
  $\rho_{i,t}$ defines the density of the persistent sites. $\rho_{i,t}=1$ if site $i$ is persistent at time $t$ and $\rho_{i,t}=0$ if the site is not. $\langle \cdot \rangle_i$ is the average over the lattice. Once the fractal is formed, at arbitrary $t$, $C(r,t)$ exhibits a correlated regime for $r\ll\xi(t)$ and a uncorrelated regime at  $r\gg \xi(t)$ where  $<\rho_{i,t}\rho_{i+r,t}>_i=<\rho_{i,t}>_i<\rho_{i+r,t}>_i$

\begin{equation} \label{CrPow}
    C(r)\sim r^{-\alpha} \quad\forall ~~ r ~~ with ~~ 1 \ll r \ll \xi(t)
\end{equation}
\begin{equation} \label{CRP}
    C(r,t)=P(t)\sim t^{-\theta} \quad\forall \quad r \gg \xi(t)
\end{equation}

being $\xi$ the correlation length for the two point correlation function of the persistent sites. It has been observed for the spin flip many dynamics in general that $\xi\sim t^{1/z}$, where $z$ is the previously mentioned domain growth exponent  \cite{ANNI,c14,mauricio,c16}. This signifies that that the length scale for the domain growth and the correlation length for two point correlation of persistent sites scale identically with time.

 If the behaviour of $C(r,t)$ for $r\ll \xi(t)$ and $r \gg \xi(t)$ coincide at $ r\sim\xi(t)$,  then one can show \cite{Mfrac}

\begin{equation}
 \alpha=z\theta
 \label{azt}
\end{equation}
The behaviour of $C(r,t)$ can be summarised in the scaling equation
\begin{equation} \label{corsc}
 C(r,t)\sim P(t)g(r/\xi(t))\sim P(t)g(r/t^{1/z})
\end{equation}
 $g(x)\sim x^{-\alpha}$ for $x\ll1$ ($r \ll \xi$) and $g(x)$ is a constant for $x\gg1$.
\begin{figure}[ht]
 \centering
\includegraphics[width=0.45\textwidth]{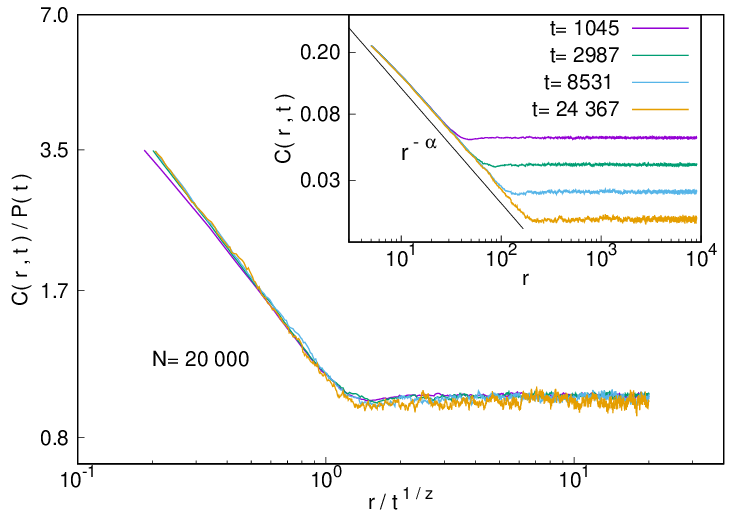}
\caption{Main plot shows the scaling equation for $C(r,t)$. Inset shows the raw data of $C(r,t)$. }
\label{IsCrDC}
     \end{figure}

The typical behavior of $C(r,t)$, as defined in Eqs. \ref{CrPow} and \ref{CRP}, is  observed in the Ising model with spin-flip dynamics\cite{Mfrac}. Inset of Fig \ref{IsCrDC} shows the numerical results for the raw $C(r,t)$. It presents $\alpha=0.742\pm 0.002$. By applying the eq. \ref{corsc} to the raw data, main of Fig. \ref{IsCrDC} shows a data collapse with $z=2.00$, holding $\alpha\approx z \theta $. The power-law decay of $C(r,t)$ indicates that the persistent sites form a fractal structure.

\begin{figure}[ht]
 \centering
\includegraphics[width=0.45\textwidth]{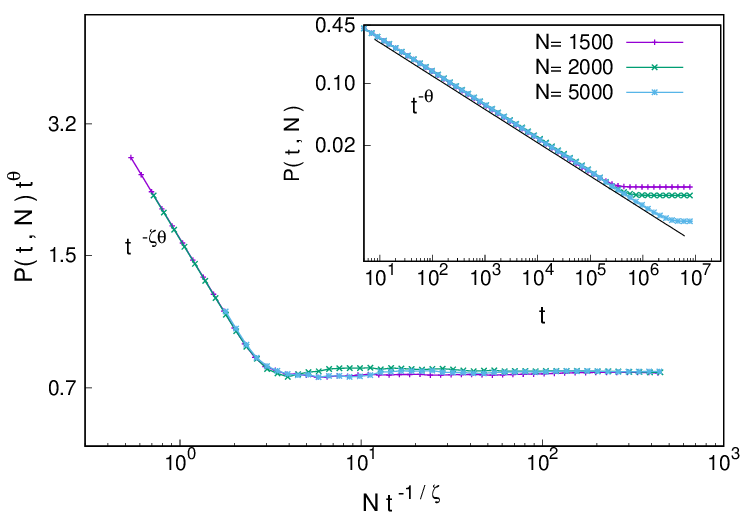}
\caption{Main plot shows the scaling of Eq. \ref{PerDceq}  for the persistence probability. Inset shows the raw data of the persistence probability. }
\label{IsPerDC}
     \end{figure}

For some finite systems,  at the ordered state the persistence probability saturates with value $P(t\rightarrow \infty, N)\sim N^{-z\theta}$ \cite{MScal}. One can summarize the behaviour of $P(t,N)$ in the scaling equation

\begin{equation} \label{PerDceq}
 P(t,N)\sim t^{-\theta} f(N/t^{1/z})
\end{equation}

when $x\gg1$ the function $f(x)$ is constant. At $x\ll1$, $f(x)\sim x^{-z \theta}$. One way to determine $z$ is by performing the data collapse using Eq. \ref{PerDceq}.  Inset of Fig. \ref{IsPerDC} shows raw data of $P(t,N)$ for different system sizes. $P(t,N)$ follows a power law with exponent $\theta \simeq 0.375$ and then saturates. Main of fig \ref{IsPerDC} shows the data collapse using eq \ref{PerDceq}. A good data collapse is obtained with $z=2.00$ and $\theta=0.375$. Values of the exponents are consistent with the exact solution \cite{TIs}.

The equation \ref{PerDceq} was originally proposed for systems where the persistence probability reaches a constant saturation value for a given system size. However it has been recently shown that the scaling behaviour of $P(t,N)$ can also exist even if $P(t,N)$ eventually decays to zero. This behaviour is observed in $P(t,N)$ for the global spin exchange dynamics \cite{Un}. In the following we present a detailed analysis of the time evolution of this dynamics.

\section{Domain size dependent dynamics}

For all the previously studied models, it has been found that the correlation length for the two point correlation of persistent sites scales identically with time as that of the length scale of ordered regions. We have discussed this scenario in previous section. The repeated confirmation of this behaviour across numerous dynamical systems has contributed to the unquestioned acceptance of the corresponding scaling relation. However, in a recent work, this assumption has been overturned, when domain-size-dependent global spin-exchange dynamics revealed two distinct length scales \cite{Un}.
It has been shown with evidence that the length scale for the growth of the spin domains grows as $t^{1/z}$, whereas the correlation length $\xi$, for two pioint correlations the persistent sites grows as $ t^{1/\zeta}$. Hence  the Eq. \ref{azt}, \ref{corsc} and \ref{PerDceq}  will measure $\zeta$ rather than $z$.

We simulate the global spin exchange dynamics with nearest domains interaction as in \cite{Un}, by  randomly selecting two spins and measuring the change of energy $\Delta H$. The energy of a one dimensional configuration is given by the Hamiltonian $H=-\sum_j s_j (\sum_i s_i)$ with index $i$ running over the spins of the nearest domains to the spin $s_j$. When $\Delta H<0$ two spins exchange positions and they exchange with probability $1/2$ if $\Delta H=0$.  For $\Delta H>0$, the spins exchange is rejected.

Results have been reported for the domain dynamics  and the persistence probability. Fraction of domain walls goes as $t^{-1/z}$ with $z=2.47\pm 0.03$ \cite{Un} and then undergo an  exponential decay until it  reaches its minimum value $2/N$. At the ordered state, two spin domains remain.

Persistence probability decay as  $t^{-\theta}$ with $ \theta = 0.445\pm0.002 $ \cite {Un} before reaching a plateau, which we refer to as a metastable state of the persistence probability and then finally it decays exponentially to zero. Persistent sites form a fractal by the time $P(t,N)$ has a power law decay and the fractal structure maintain it's exsistence until the metastable state. When the fractal structure of the persistent sites start to get destroyed, $P(t,N)$ become exponential. The correlation length of the two-point correlation for the persistent sites  was found to scale as $\xi(t)\sim t^{1/\zeta}$ with $\zeta\approx 1$ \cite{Un} .

One should note that the nature of domain dynamics and the dynamical behaviour of the persistence probability remain similar even when the spin exchanges are accepted with probability $1$ or $0$ for $\Delta H=0$ [Appendix A]. Also the exponents $\theta$, $z$ and $\zeta$ remain the same. Only the exponential decay of the persistence probability after reaching the plateau requires spin exchanges with probability $1/2$ for $\Delta H=0$. The metastable state and the exponential decay of $P(t,N)$ are system size dependent and one can determine a scaling equation for these regimes.

At the ordered state, two spin domains of opposite orientation remain in the lattice. Once the spins of opposite sign located at different domain boundaries are selected, they exchange positions with probability $1/2$. Two domain walls behave like pure random walkers that will eventually cover the entire lattice killing the remaining persistent sites. Distance covered by the random walkers, $\ell$,  grows as $\ell\sim \sqrt{D t}$.  For a global spin exchange with random selection as described here, the movement of the domain walls depends on the probability of selecting a spin at a domain wall and then choosing another spin of opposite state located at a domain wall. Consequently, the conditional probability implies that the diffusion constant $D\sim d_w$. On an average, the average domain size is same as the legth $\ell$ at the ordered state. As in 1-d, $d_w \sim \frac{1}{\ell}$, $\ell\sim t^{1/3}$. Writting $\ell\sim t^{1/z_d}$, we write $z_d=3.00$ for the dynamics of the domain walls to cover the entire lattice after reaching the ordered state.

\begin{figure}[ht]
\centering
\includegraphics[width=0.45\textwidth]{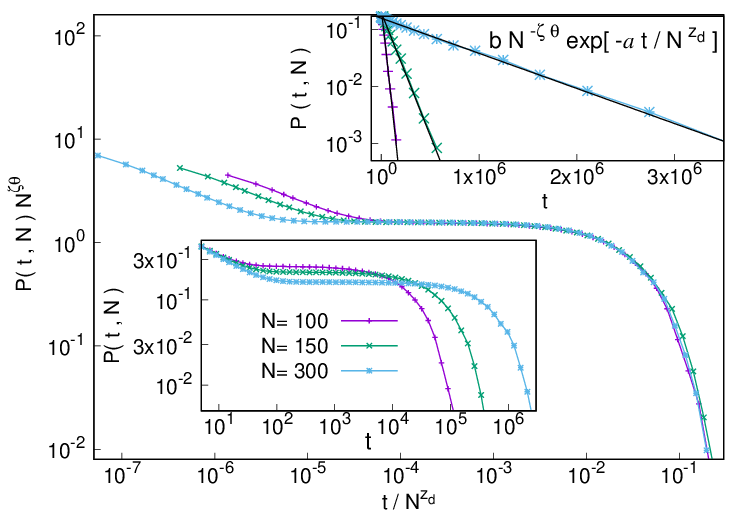}

\caption{Main shows the scaling of Eq. \ref{PerDceq} for the persistence probability with $z_d=2.93$, $\theta=0.4$ and $\zeta=1.00$. With such exponents, top inset shows the fitting for the exponential decay of $P(t,N)$ in a log-normal plot, using $a\approx 25.2 $ and the prefactor $b\simeq 1.51$. Bottom inset shows the raw data. }

 \label{SPPerDC}
     \end{figure}

Following the previous argument, $z_d$ will be the scaling exponent for the exponential decay of the persistence probability.  At this stage $\ell \sim  N$, hence $t \sim N^{z_d}$. At the ordered state when $t < N^{z_d}$,   $P(t,N)\sim N^{-\zeta\theta}$ while persistence is at the metastable state. $P(t,N)\sim N^{-\zeta\theta} exp(at/N^{z_d})$ at $t\gg N^{z_d}$ (Fig.  \ref{SPPerDC} ).
One can summarise these regimes of $P(t,N)$ with the equation
\begin{equation} \label{SPPerDceq}
 P(t,N)\sim N^{-\zeta\theta} f(t/N^{z_d})
\end{equation}
when $x\ll 1$ the function $f(x)$ is constant and at $x\gg 1$ $f(x)=exp(-ax)$. The scaling equation \ref{SPPerDceq} shows a good data collapse  using $z_d=2.95\pm 0.02$ (Fig. \ref{SPPerDC}) for the system sizes that can be achieved given the computational power.

The spatial structure of the persistent sites has been previously characterized by measuring two point correlation, distribution of the distances between persistent sites and the box counting method, as persistent sites form fractals with fractal dimension $d_f\simeq 0.67$ \cite{Un}. Scaling behaviour the two point correlation has been previously studied. Here we study the scaling behaviour for the other two measurements.

Box-counting method directly measures the fractal dimension for the persistent sites. Let us define $M_t(s)$ as the average number of persistent sites in a box of length $s$ (discarding empty boxes) at time $t$ \cite{Mfrac}. $M(s) \sim s^{d_f}$ where $d_f$ is the fractal dimension. $M_t(s)$ can be related with $C(r,t)$ by

\begin{equation}
\label{boxint}
 M_t(s)\sim \int_0^s C(r,t)dr
\end{equation}
In the uncorrelated regime, for $r\gg\xi$ from [Eq. \ref{CRP}] and Eq. \ref{boxint},  $ M_t(s)= sP(t)$.
Two point correlation function of the persistent sites for the domain size dependent dynamics for $r\ll \xi$  presents a time dependence $C(r,t)\sim r^{-\alpha} t^{\alpha/\zeta-\theta} $ \cite{Un}. Using eq. \ref{boxint}, this time dependence also appear for  $M_t(s)$ for $s\ll\xi$. Hence, in the correlated regime, when $r\ll \xi$
\begin{equation}
 M_t(s)=\int_0^s  r^{-\alpha} t^{\alpha/\zeta-\theta} dr= s^{-\alpha+1} t^{\alpha/\zeta-\theta}
 \label{boxa}
\end{equation}

\begin{figure}[ht]
\centering
\includegraphics[width=0.47\textwidth]{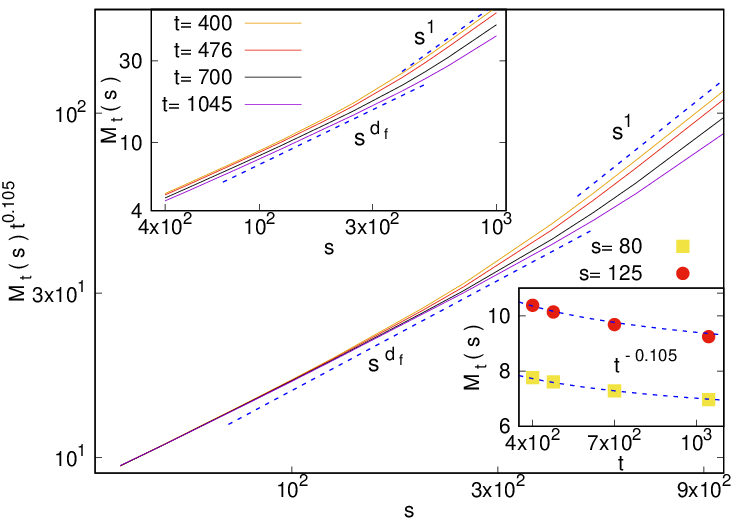}
\caption{ Main plot shows $M_t(s)$ for different $t$, rescaled by the time dependence. Top inset shows the raw data with a power law fitting using $d_f=0.670$. Bottom inset is the time dependence in $M_t(s)$ for $r\ll\xi$.}
 \label{SPM}
     \end{figure}

Putting the previously obtained values of $\alpha, \zeta$ and $\theta$ \cite{Un}, we get $M(t) \sim t^{\alpha/\zeta-\theta} \sim t^{-0.105}$ that agrees with the numerics (bottom inset of Fig \ref{SPM}). Dividing Eq. \ref{boxa} by this empirical $M(t)$ yields a collapse, in the correlated regime, for the $M_t(s)$ curves measured at different  $t$ [Fig. \ref{SPM}].

From Eq. \ref{boxa} and $M(s) \sim s^{d_f}$, one obtains $ d_f=1-\alpha$. In general for spatial dimension $d$ \cite{Mfrac}
\begin{equation}
  d_f=d-\alpha
  \label{alph}
\end{equation}

 One can also determine the fractal dimension of the fractal formed by the persistent sites through the number distribution of the distances between persistent sites. Let us define $l_p$ as the distance between persistent sites where the consecutive persistent sites are separated by a unit distance. Let $n(l_p, t)$ be the frequency of $l_p$ normalised by the system size $N$ \cite{Mmod4}. In the presence of a fractal structure, the number distribution of the distances between persistent sites for $l_p\ll \xi$ will be
 \begin{equation}
  n(l_p)\sim l_p^{d_f+d}
 \end{equation}
 where $d$  is the lattice dimension and in our case, $d=1$. From this measurement we obtain a good fit with $d_f=0.670\pm0.003$.

For a one-dimensional periodic lattice  $\sum_{l_p} n(l_p,t)=P(t)$, since the number of intervals between persistent sites is same as the number of persistent sites. Hence

\begin{equation}
\sum_i l_{p_i} n(l_{p_i},t)= 1
\label{nor}
\end{equation}

Now, we can form a scaling equation for $n(l_p,t)$ as
\begin{equation}
 n(l_p,t)\approx A(t)f(l_p/\xi)
  \label{scaa}
\end{equation}
where $f(x)$ is a homogeneous function of the dimensionless variable $x=l_p/\xi$. $A(t)$ can be determined by the condition of Eq. \ref{nor} that can be approximated in continuous space as $\int_0^\infty l_p n(l_p,t) d l_p\approx1$. Replacing $ n(l_p,t)$ from Eq. \ref{scaa} we write
\[
 \int_0^\infty l_p A(t)f(l_p/\xi)d l_p\approx 1
\]

 We can write this integral in terms of the dimensionless variable $x$, as $l_p=x \xi(t)$ and $dl_p=\xi dx$
\begin{equation}
 A(t)\xi^{2} \int_{0}^{\infty} x f(x) dx  \approx 1
\end{equation}

The integral $\int_{0}^{\infty} x f(x) dx$ is not time dependent hence

\begin{equation}
 A(t)\sim \xi(t)^{-2}
\end{equation}

As $\xi\sim t^{1/\zeta}$, the scaling equation \ref{scaa} will be
\begin{equation}
 n(l_p,t)\sim t^{-2/\zeta} f(l_p / t^{1/\zeta})
 \label{scDsP}
\end{equation}
for $x\ll1$ $f(x) \simeq x^{-(d_f+d)}$, hence
\[ n(l_p,t)\sim t^{(-2+d_f+d)/\zeta} ~ l_p^{-(d+d_f)}\]
From Eq. \ref{alph} taking $-d+d_f=-\alpha$
\begin{equation}
 n(l_p,t)\sim t^{-\alpha/\zeta} ~ l_p^{-(d+d_f)}
 \label{ns}
\end{equation}

\begin{figure}[ht]
\centering
\includegraphics[width=8cm,height=7cm]{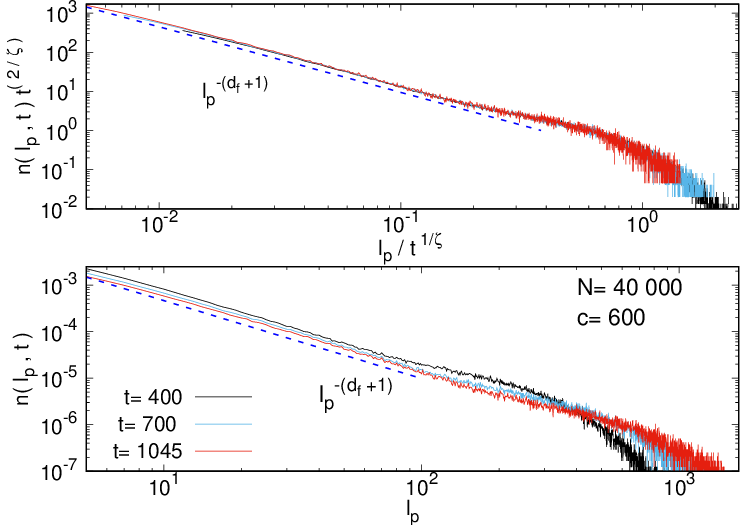}
\caption{Top plot shows the scaling of Eq. \ref{PerDceq} for the number distribution with $\zeta=1.00$. Bottom plot shows the raw data. $d_f=0.670$}
 \label{SPDCDi}
     \end{figure}

For $x\gg1$, $f(x)$ will be an exponential function of $l_p$ and $t$, which can be seen from the raw data in the bottom panel of Fig. \ref{SPDCDi}. A data collapse can be obtained with $\zeta=1.00$ using the scaling equation, Eq. \ref{scDsP} for the domain size dependent dynamics.

One can also determine the behaviour for the probability distribution  $D(l_p,t)$, for the  distances between persistent sites. In the regime $x\ll 1$, Eq. \ref{ns} yields

\begin{equation}
 D(l_p,t)=\frac{n(l_p,t)}{\sum n(l_p,t)}\sim\frac{n(l_p,t)}{P(t)}\sim t^{-\alpha/\zeta+\theta} l_p^{-(d_f+1)}
\end{equation}

The time dependence for  $D(l_p,t)$ comes out to be $t^{0.105}$, inverse of $M_t(s)$ given in Eq. \ref{boxa}.

         \begin{figure}[ht]
\centering
\includegraphics[width=0.44\textwidth]{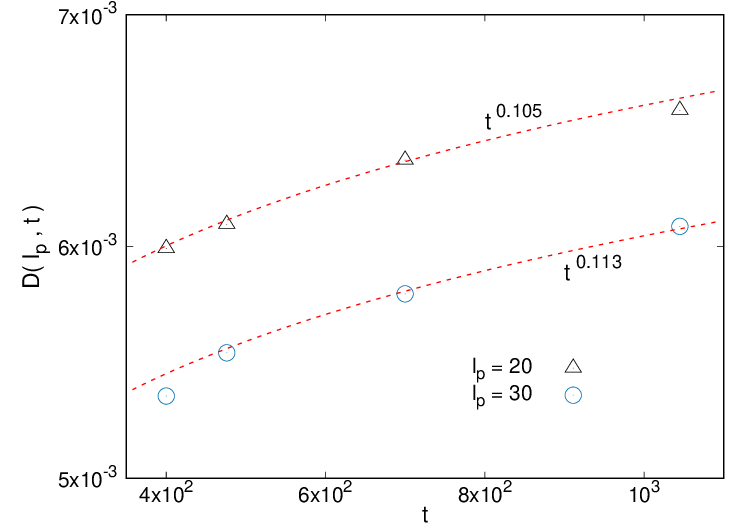}
\caption{Time dependence in the probability distribution $D(l_p,t)$ for $l_p\ll \xi(t)$. The curve for $l_p=30$ has been multiplied by a prefactor of 1.8 for presentation purposes.}
 \label{SPDistp}
     \end{figure}

 The numerical results obtained for this time dependence from $D(l_p,t)$ are shown in Fig. \ref{SPDistp}.  This time dependence in $M_t(s)$, $D(l_p,t)$ and $C(r,t)$  exists for the domain size dependent dynamics as $\alpha\neq \zeta \theta$ \cite{Un}.

 Persistence probability has not been studied for the global spin exchange dynamics with nearest neighbours interactions, which can nbe refereed as the Schelling model. As the global spin exchange is one of the ingredients for having two lengths scales, in the following section we present a study on the Schelling model, a global spin exchange dynamics that is simpler and more basic than that of the domain size dependent dynamics.

\section{Schelling Model }
The Schelling model we study consist of binary spins arranged in a one-dimensional lattice of size $N$. Each spin interacts with its nearest neighbours and the system is not interacting with external forces. The Hamiltonian for a single spin configuration is $H=- \sum_{i}^N s_i ( s_{i-1}+ s_{i+1} )$, where the spin states  $s=\{\pm 1\}$. Two randomly selected spins exchange positions if the change in energy $\Delta H<0$, or they exchange positions with probability $1/2$ if $\Delta H=0$. They do not exchange positions if $ \Delta H> 0$. One update starts with the random selection of two spins and $N$ updates  are equivalent to one unit of time $t$.

At the ordered state of the Schelling model, two spin domains remain and just like the domain size dependent dynamics, once the spins of opposite orientation located at the domain boundaries are selected, they can exchange positions with probability $1/2$. Following the same argument given in the previous section for the domain size dependent dynamics, the Schelling model also exhibits a characteristic length scale that evolves as $ ell \sim t^{-1/z_d}$ with $z_d=3.00$ at the ordered state.

 The persistence probability for the Schelling model has not been previously studied.  Following the definition of the persistence probability used in \cite{Un} for the global spin exchange dynamics, we take the persistence probability $P(t,N)$ as the probability that a site remains unaffected by spin exchange until time $t$.

     \begin{figure}[ht]
\centering
\includegraphics[width=0.45\textwidth]{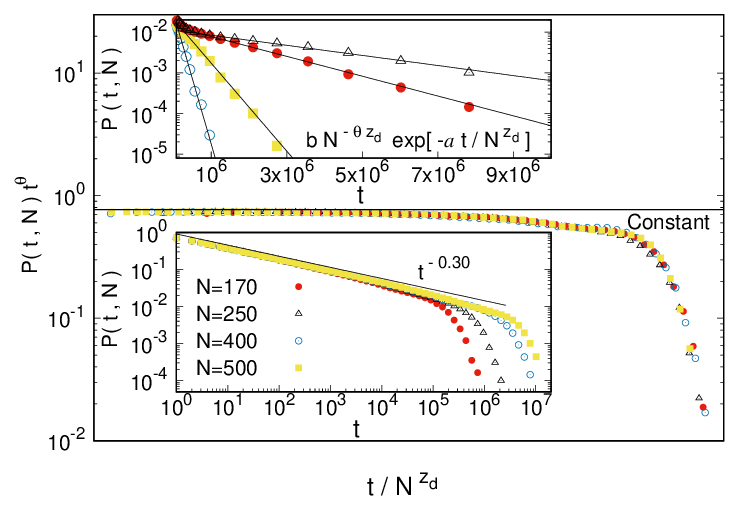}
\caption{Top inset shows the fitting for the exponential decay of $P(t,N)$ in a log-normal plot with $z_d=3.00$, $\theta=0.300$ $a \approx 36.7 $ and  prefactor $b\approx 3.00$. With the same exponents $ \zeta$ and $\theta$, main  shows the scaling of Eq. \ref{PerDceqSc} for the persistence probability. Bottom inset shows the raw data.}
\label{PerDCSc}
     \end{figure}

For Schelling, $P(t,N)$ decays as a power law with exponent $\theta= 0.300\pm 0.001$  and then it decays exponentially to zero (Fig. \ref{PerDCSc}). Being $\ell\sim t^{1/z_d}$ the distance covered by the random walk of the domain walls  in the ordered state of the spin lattice, one can summarise the behaviour of $P(t,N)$ with

\begin{equation} \label{PerDceqSc}
 P(t,N)\sim t^{-\theta} f(t/N^{z_d})
\end{equation}

 when $x\ll1$ the function $f(x)$ is constant. At $x\gg1$, $f(x)\sim x^{\theta}exp(-ax)$  where $a$ is a constant that depends on the details of the dynamics (Fig. \ref{PerDCSc}). At $t\gg N^{z_d}$; $P(t,N)\sim N^{-z_d\theta}exp(-at/N^z_d)$.
Dsata collapse is obtained with $z_d=3.00\pm 0.02$ using the scaling equation \ref{PerDceqSc} [Fig. \ref{PerDCSc}].

 A correlation length characterising the spatial structure of persistent sites during the ordering dynamics cannot be extracted from a finite-size scaling of $P(t,N)$ and the persistent sites are not forming a mono-fractal as $P(t,N)$ decays exponentially to zero after the power law decay.

\section{Discussion and  Conclusions}

Previously it was shown that the domain size dependent dynamics present two scaling exponents: one for the growth of the spin domains and another for the power law decay and metastable state of $P(t,N)$. We determined a third scaling exponent for the exponential decay of $P(t,N)$. For the domain size dependent dynamics, in the ordered state of the spin lattice, independent of the previous structure of the persistent sites, the rate at which the persistent structure evolves is dominated by the random walk made by the last two domain walls.  The ordering of the system for the domain size dependent dynamics is governed by spin exchanges with $\Delta H<0$. The scaling exponents $z$, $\zeta$ and $\theta$ yield similar values for the exchange of spins with probability $1$, $0$ and $1/2$ when $\Delta H=0$. For the domain size dependent dynamics, in the ordered state, one can have a walker picture of the domain walls, where random walks move with a diffusion $D\sim 1/d_w$.  However, the dynamics at the ordering of the system is more complex and beyond the scope of simple minded random walk pictures as the coarsening of the system is affected by local increases of energy  when  a spin that already has a negative local energy moves to a site where its energy becomes even lower[Appendix B].

The whole dynamics of Schelling is governed by spin exchanges made when $\Delta H=0$. For the Schelling model, we present results on the persistence probability for the first time. The scaling exponents $z_d$ measured from $P(t,N)$ and the domain growth exponent $z$ for the Schelling model have the same value $3.00$. We gave an argument for getting $z=3$ at the ordering of the dynamics, which considers that two spins exchanging positions can be seen as two spins flipping simultaneously at a distance. As explained in [Appendix B], this approach is guaranteed only for the analysis of coarsening. The rules for the evolution of the Schelling model allow local increases of energy. However, this local increase consists in moving a spin with local energy greater than zero to a place where it has the same energy greater than zero, such that  it is not contributing to coarsening. However,  this local increase of energy might affect the persistence probability during the power law decay.

In general. in the ordered state of the global spin exchange dynamics, the boundary spins of the remaining two domains continue exchanging positions with probability $1/2$, giving rise to $P(t,N)$ decaying exponentially to zero. The exponential decay is of the form $g(t/N^z)=exp[at/N^z]$ where $a$ is a constant.

One can not obtain a correlation length for the persistent sites from a finite size scaling of $P(t,N)$. Determining the correlation length for the two point correlation of the persistent sites for the Schelling model is complex as $P(t,N)$  goes to zero instead of saturating or having a metastable state.

\acknowledgements

Participation of DH in this work was financially supported by SECIHTI scolarship ``becas nacionales''.

\appendix
\section{The dynamics in the absence of stochastic spin exchanges}

\begin{figure}[h!]
\centering
\includegraphics[width=.44\textwidth]{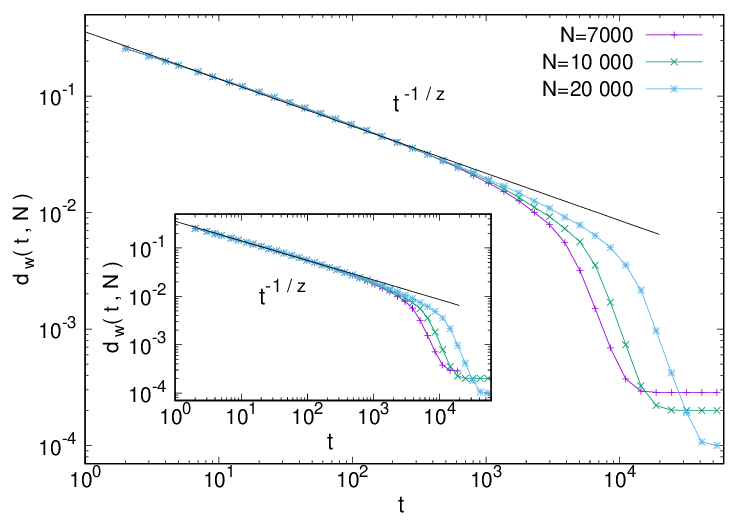}
\caption{Main shows  $d_w(t, N)$ when the definite spin exchange is made for $\Delta H=0$. Inset shows $d_w(t, N)$ when status-quo is maintained. $d_w(t,N)$ has a  power law decay  with $z\approx2.47$ for both cases.}
\label{DwNodiff}
     \end{figure}

 We studied the domain size dependent dynamics mentioned in the paper, in the absence of stochastic spin exchanges. As previously, we measure the change of energy $\Delta H$ of two randomly selected spins, if $\delta H<0$ the spins definitely exchange positions, but when $\Delta H=0$, we don't exchange spins with probability 1/2. There are two cases one can study. We can exchange spins  with probability 1 or with probability 0 maintaining the status-co. For all these three cases, the exponents  don't change. Below we show the decay of the domain walls for the value of z  (Fig. \ref{DwNodiff}).

     \begin{figure}[!ht]
\centering
\includegraphics[width=.44\textwidth]{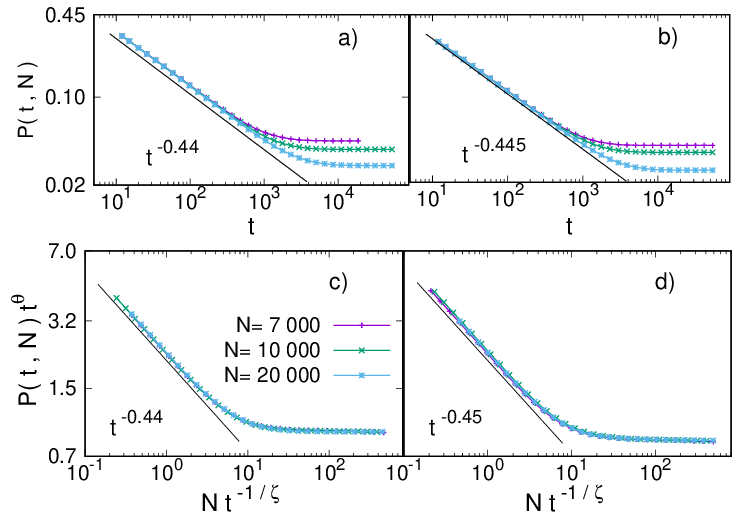}
\caption{  a) shows the raw data of $P(t,N)$  maintaining the status-co, it presents $P(t)\sim t^{-\theta}$ with $\theta = 0.44$. c) Shows the data collapse for $P(t,N)$ measured in  a), using  $\zeta=1.00$  and $\theta = 0.44$. b) shows the raw data of $P(t,N)$  for definite spin exchanges at $\Delta H=0$, it presents $\theta = 0.445$.  d)  shows the data collapse for $P(t,N)$ meassured in b).  It is obtained  using $\zeta=1.02$  and $\theta = 0.445$.}
\label{DCH0}
\end{figure}

     In the ordered state of the spin system, when only two domains remain,  $\Delta H $  for the pair of spins of opposite orientations, located at different domain boundaries, is equal to zero.
       If spins exchange their positions with probability $1$, the lattice will rotate to the left or to the right,  depending on the randomly selected pair of spins and the persistence probability  will reach a  zero value. If the status-quo is maintained, in the ordered state the persistence probability will saturate.
       The persistence probability and its data collapse for these two  dynamics are shown in Fig. \ref{DCH0}.

\section{Local increase of energy}

Following the rules for the Schelling model of exchanging two spins, one located at site $i$ and another at $j$, one can categorise four types of allowed spins exchanges. Let the energy of an arbitrary spin at site $k$ be $H_k=-s_k( s_{k+1}+s_{k-1}$ and the total change of energy caused by the spins exchange  be $\Delta H$
\begin{enumerate}
 \item Diffusive: $\Delta H=0 $ with  $H_i=H_j=0$
 \item Local increase of energy: $\Delta H=0$  with $H_i<0$ and $H_j>0$
 \item Local decrease of energy: $\Delta H<0 $ with  $H_i>0$  and $ H_j=0$
\item Decrease of energy: $\Delta H<0 $ with  $H_i>0$ and  $H_j>0$
\end{enumerate}

Coarsening of two spin domains can occur when one of the selected spins, located at, let us say $i$, it has $H_i>0$ and it is surrounded by spin domains with opposite orientation. Coarsening occurs with movements of type 3) and 4).
Even when the Schelling model has a local increase of energy, from the point of view of the ordering of the system, two spins exchanging positions might be seen as two spins flipping during the ordering of the dynamics.
The spin exchange of type 2, is not considered in the random walk picture to determine $z=3$ as  a spin with $H_i>0$ is not located in a domain wall, but it is not  contributing to the domain growth,  since the spin exchange of type 2) only exchange of place the local configurations. However, persistence probability  might detect those spin exchanges and for this measurable the Schelling model might not be comparable with a model of random walkers.

For the domain size dependent dynamics, the dynamical rules allow spin exchanges that locally increase the energy in two situations
\begin{enumerate}

 \item  A spin with negative local energy goes to a place with even less energy.
 \item A spin with positive local energy moves inside a domain where it has the same positive energy (like Schelling spin exchange type 2).
\end{enumerate}

The type of spin exchange 1) contributes to the coarsening of the system and it can create domain walls.

\end{document}